\documentclass[11pt]{article}
\usepackage[a4paper,margin=2.5cm]{geometry}
\usepackage[T1]{fontenc}
\usepackage[scaled=0.92]{helvet}
\usepackage{amsmath,amsthm,mathtools}
\usepackage{newtxtext}\usepackage{newtxmath}
\usepackage{graphicx}
\usepackage[super,sort&compress]{natbib}
\usepackage[protrusion=true,expansion=false]{microtype}
\usepackage{xcolor}
\usepackage{titlesec}
\usepackage{authblk}
\usepackage[colorlinks=true,linkcolor=black,citecolor=black,urlcolor=black]{hyperref}
\usepackage{caption}
\usepackage{booktabs}
\usepackage{placeins}
\usepackage{enumitem}
\usepackage[skins,breakable]{tcolorbox}
\definecolor{eqx}{HTML}{0072B2}
\newtcolorbox{protobox}[1]{enhanced,arc=0mm,boxrule=0mm,leftrule=1mm,colframe=eqx,colback=eqx!4,
  colbacktitle=eqx!4,coltitle=black,fonttitle=\sffamily\bfseries,title={#1},left=3mm,right=3mm,top=1.5mm,bottom=1.5mm,
  fontupper=\small}

\titleformat{\section}{\sffamily\bfseries\large}{}{0pt}{}
\titleformat{\subsection}{\sffamily\bfseries}{}{0pt}{}
\titlespacing*{\section}{0pt}{14pt}{4pt}
\titlespacing*{\subsection}{0pt}{10pt}{2pt}
\providecommand{\ket}{}\renewcommand{\ket}[1]{\lvert #1\rangle}
\providecommand{\bra}{}\renewcommand{\bra}[1]{\langle #1\rvert}
\providecommand{\braket}{}\renewcommand{\braket}[2]{\langle #1\vert #2\rangle}
\newcommand{\vac}{\ket{0}}
\newcommand{\xt}{\ket{\eta_x}}

\newcommand{\E}{\mathbb E}
\DeclareMathOperator{\Pf}{Pf}
\newtheorem{theorem}{Theorem}

\title{\sffamily\bfseries Optimal fermionic overlap estimation\\without classical shadows}
\author[1, $\dagger$]{Aaron Fitzpatrick}
\author[1,*, $\dagger$]{Gerardo Adesso}
\author[2]{Aaron Miller}
\author[1,*]{Guillermo Garc\'ia-P\'erez}
\affil[1]{Algorithmiq UK Ltd, 1 Blossom Yard, Fourth Floor, London, United Kingdom, E1 6RS}
\affil[2]{Algorithmiq Computing Ltd, 104 Lower Baggot Street, Dublin, Dublin 2, D02 Y940, Ireland}
\affil[*]{\footnotesize Corresponding authors: gerardo.adesso@algorithmiq.fi, guille@algorithmiq.fi}
\affil[$\dagger$]{\footnotesize These authors contributed equally to this work}
\date{\today}

\begin{document}
\maketitle

\begin{abstract}
\noindent Many quantum algorithms for chemistry and materials need only the overlaps of a trial state, prepared on a quantum computer, with many classically known Slater determinants, often chosen only after the experiment.
Most approaches to overlap estimation rely on some classical shadow variant.
We introduce \textit{Equinox}, a protocol that computes these overlaps from a single measurement setting where each qubit is measured in the equatorial plane of its Bloch sphere, thus requiring no entangling gates.
Each shot yields an unbiased estimator of all overlaps, computed classically through one Pfaffian.
Equinox offers four advantages over shadow-based approaches:
(i) entangling-gate-free measurement, versus $O(n^2)$ gates for standard fermionic shadows;
(ii) optimal-on-average estimator variance that does not grow with system size;
(iii) orders-of-magnitude faster, numerically stable classical post-processing, with faster quantum hardware execution;
and (iv) no ancilla needed even for odd particle numbers.
In exact benchmarks at half filling on $8$ to $48$ qubits, matchgate and orbital-rotation shadows require $2$ to $18$ times more shots than Equinox.
We test the protocol on a superconducting device with no noise mitigation.
For a $20$-qubit H$_{10}$ trial state, Equinox recovers the noiseless quantum-classical auxiliary-field quantum Monte Carlo (QC-AFQMC) and tailored coupled-cluster energies within statistical error, whereas matchgate shadows with the same number of shots cannot resolve even the largest overlaps.
For a stretched $24$-qubit H$_{12}$ chain, Equinox resolves overlaps in circuits of up to $415$ two-qubit gates, and QC-AFQMC converges to $0.9\pm2.9$\,mHa below the active-space density matrix renormalisation group energy.
\end{abstract}

\section*{Introduction}
Quantum computers can prepare and manipulate strongly correlated electronic states that are hard to represent classically.
Present devices are noisy, however, and are used most effectively in hybrid workflows, in which the quantum computer prepares the correlated state and a classical computer performs the rest~\cite{Huggins2022,RobledoMoreno2025,Kanno2026}.
The quantum and classical parts then communicate through measurement data, and two costs decide whether a calculation is practical: the \emph{quantum cost}, that is the number, variety, and depth of the circuits that must be run on the device, and the \emph{classical cost} of turning the measurement record into the quantities the classical algorithm needs.

For many of the hybrid algorithms proposed for chemistry and materials, those quantities are \emph{overlaps}
\begin{equation}
  c_\varphi=\braket\psi\varphi
  \label{eq:task}
\end{equation}
of a trial state $\ket\psi$ prepared on the quantum computer, for instance a correlated trial wavefunction, with classically specified target states $\ket\varphi$, typically Slater determinants.
In QC-AFQMC, each step of the random walk needs the overlap of the trial with the walkers~\cite{Huggins2022,Zhang2003,ZhaoQPU2026}.
In tailored coupled cluster (TCCSD)~\cite{Kinoshita2005,Morchen2020,Scheurer2024}, ratios of overlaps with the Hartree-Fock and singly and doubly excited active-space determinants fix the strongly correlated active-space cluster amplitudes while dynamical correlation across the external orbitals is solved classically, restoring convergence in multireference regimes where standard single-reference coupled cluster fails.
Mixed estimators built from overlaps likewise correct the energies of sample-based quantum diagonalisation and selected configuration interaction~\cite{Lenihan2026,RobledoMoreno2025,Kanno2026,Sharma2017}, and certifying the input state of quantum phase estimation means estimating overlaps with many determinants~\cite{Fomichev2024,Berry2025}.
In these applications the target states are often numerous, up to millions for state certification, and are frequently not known when the quantum computer runs, as the walkers of QC-AFQMC are generated only as the walk proceeds. What is needed is therefore a classical record of
measurement outcomes from which any overlap can be computed afterwards.

The difficulty is that an overlap is a complex number, whereas measuring $\ket\psi$ on its own yields probabilities that discard its phase, which can only be recovered by interfering $\ket\psi$ with a reference state.
Existing phase-sensitive protocols pay for this on the quantum side, the classical side, or both: interferometric schemes such as the Hadamard test require ancilla qubits and controlled state-preparation circuits~\cite{Cleve1998}; randomised shadow protocols based on Clifford~\cite{Huang2020,Huggins2022}, matchgate~\cite{Zhao2021,Wan2023,Nappi2026} or orbital-rotation~\cite{Low2022,Zhao2026,NappiArienzo2026} circuits trade controlled operations for deep, randomly sampled measurement circuits, often with extra ancillas or a single-shot variance that grows with the number of qubits or particles.
Particle-preserving shadows~\cite{West2026} recover only $|\braket\psi\varphi|^2$, and so lose the phase.
Because classical decoding must be repeated across all targets and shots (and in QC-AFQMC across tens of thousands of walkers at each propagation step) both its runtime and its numerical conditioning quickly become limiting.

Here we show that a single measurement setting, fixed in advance, suffices to estimate all of these overlaps with optimal statistical efficiency.
In \emph{Equinox}, the trial state is prepared in an equal superposition with the fermionic vacuum, with a controllable phase on the trial branch, and each qubit is measured in the equatorial plane of its Bloch sphere.
Because the vacuum has equal weight on all equatorial outcomes, no outcome is wasted or overweighted, and each shot yields an unbiased single-Pfaffian estimate of all target overlaps at once with no random measurement circuits or classical shadows.
On average over trial and target states, the resulting estimator variance is independent of system size and attains the minimum possible for any orthonormal-basis measurement read against the vacuum.

Below, we first formulate the Equinox protocol and establish its ancilla-free preparation and single-Pfaffian estimator.
We then prove its average-case statistical optimality and benchmark its quantum, statistical and classical scaling against fermionic shadow protocols up to $160$ qubits, before demonstrating unmitigated overlap estimation on superconducting processors for $20$-qubit H$_{10}$ (feeding both QC-AFQMC and TCCSD) and for a stretched $24$-qubit H$_{12}$ chain across circuits of up to $415$ two-qubit gates.

\section*{Results}

\subsection*{The Equinox protocol}
\begin{figure}[t]
\centering
\includegraphics[width=\textwidth]{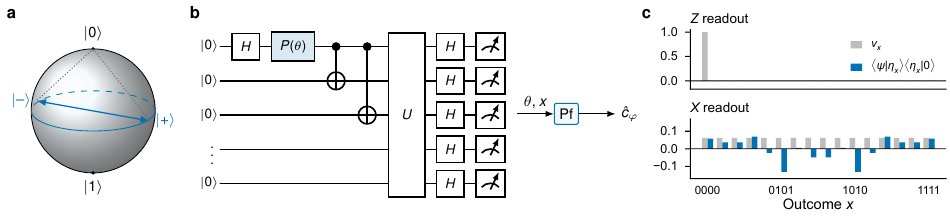}
\caption{\textbf{Equinox reads overlaps against the vacuum, in the equatorial plane.}
\textbf{a}~Bloch sphere of a single mode ($\ket0$ empty, $\ket1$ occupied).
Any equatorial readout axis such as $X$ ($\ket\pm$) splits the vacuum evenly, giving uniform $n$-qubit vacuum probabilities $|\braket{\eta_x}0|^2=2^{-n}$.
\textbf{b}~Ancilla-free circuit starting from $\ket{0\cdots0}$: $H$ and $P(\theta)=\mathrm{diag}(1,e^{i\theta})$ on $j_1$ followed by CNOTs to $j_2,\dots,j_\zeta$ prepare $\frac1{\sqrt2}(\vac+e^{i\theta}\ket{\mathrm{HF}})$; the particle-conserving trial circuit $U$ fixes $\vac$ and produces $\ket{\chi_\theta}$ (Eq.~\eqref{eq:probe}), read out in the $X$ basis across all shots to yield the single-Pfaffian estimator $\hat c_\varphi$ (Eq.~\eqref{eq:pfaffian}) for any target $\ket\varphi$.
\textbf{c}~Vacuum probability $v_x$ (grey) and interference amplitude $\braket\psi{\eta_x}\braket{\eta_x}0$ (blue) for $n=4$, $\zeta=2$: in the $Z$ readout the interference vanishes identically, whereas in the $X$ readout all outcomes carry uniform vacuum weight and non-zero interference.}
\label{fig:concept}
\end{figure}

We consider $n$ fermionic modes, encoded in $n$ qubits by the Jordan--Wigner transformation, under which the vacuum is $\vac=\ket{0\cdots0}$ and each occupation-number state is a computational-basis state.
The trial state $\ket\psi$ has $\zeta\ge1$ particles, so that $\braket0\psi=0$, and the targets $\ket\varphi$ are $\zeta$-particle Slater determinants.
Equinox reads each qubit along an axis in the equatorial plane of its Bloch sphere.
For definiteness we take the $X$ basis, $\xt=\bigotimes_{j=1}^n\ket{\pm}_j$ with $\ket+$ for $x_j=0$ and $\ket-$ for $x_j=1$, where $\ket\pm=(\ket0\pm\ket1)/\sqrt2$, although the protocol can use general equatorial measurements.
Box~1 and Fig.~\ref{fig:concept} summarise the protocol, which we describe in the following.

\begin{figure}[tb]
\begin{protobox}{Box 1 \textbar{} The Equinox protocol}
\textbf{On the quantum computer:}
\begin{enumerate}[leftmargin=*,itemsep=2pt,topsep=2pt]
\item Prepare the trial state in an equal superposition with the vacuum, with a phase $\theta$ on the trial branch, $\frac1{\sqrt2}(\vac+e^{i\theta}\ket\psi)$; $\theta$ cycles through four quarter turns, or two opposite values for real states.
\item Read each qubit in the $X$ basis, using the same readout circuit across all shots; store the phase $\theta$ and outcome $x$.
\end{enumerate}
\textbf{On a classical computer, for target $\ket\varphi$:}
\begin{enumerate}[leftmargin=*,itemsep=2pt,topsep=2pt]\setcounter{enumi}{2}
\item Compute for each shot the number $\hat c_\varphi=2^{\frac{n}{2}+1}\,e^{i\theta}\braket{\eta_x}\varphi$: a single Pfaffian for a Slater determinant.
\item Average over the shots. The mean is the overlap $\braket\psi\varphi$ and, on average over trial and target states, the statistical error per shot is independent of the system size.
\end{enumerate}
\end{protobox}
\end{figure}

For a phase $\theta$ drawn from a fixed set, preparing the superposition
\begin{equation}
  \ket{\chi_\theta}=\tfrac1{\sqrt2}\bigl(\vac+e^{i\theta}\ket\psi\bigr)
  \label{eq:probe}
\end{equation}
and measuring in the $X$ basis $\{\xt\}$ gives, with $v_x=|\braket{\eta_x}0|^2$ the vacuum probability of outcome $x$, the outcome probabilities
\begin{equation}
  P(x\,|\,\theta)=\tfrac12\,v_x+\tfrac12\,|\braket{\eta_x}\psi|^2+\mathrm{Re}\bigl[e^{i\theta}\braket0{\eta_x}\braket{\eta_x}\psi\bigr].
  \label{eq:fringe}
\end{equation}
The first two terms are the probabilities of the vacuum and of the trial on their own, and carry no phase information.
The third term, the interference between the two branches, is linear in $\ket\psi$ and keeps the phase of its amplitude on $\xt$.
It is isolated by weighting each shot with $e^{i\theta}$ and averaging over the phases with probabilities $p(\theta)$ such that
\begin{equation}
  \textstyle\sum_\theta p(\theta)\,e^{i\theta}=\sum_\theta p(\theta)\,e^{2i\theta}=0 ,
  \label{eq:phases}
\end{equation}
for instance the four quarter turns $\theta\in\{0,\frac\pi2,\pi,\frac{3\pi}2\}$ with equal probabilities (any $K\ge3$ equally spaced phases, or $\theta$ drawn uniformly from $[0,2\pi)$, also satisfy Eq.~\eqref{eq:phases}; dividing shots deterministically across the phases removes inter-phase variance, and cycling them in rounds guards against device drift).
This removes the first two terms and leaves
\begin{equation}
  \textstyle\sum_\theta e^{i\theta}P(x\,|\,\theta)p(\theta)=\tfrac12\braket\psi{\eta_x}\braket{\eta_x}0 .
  \label{eq:measured}
\end{equation}

These interference terms determine the overlaps.
Expanding $c_\varphi$ in this basis and multiplying and dividing each term by $v_x$,
\begin{equation}
  c_\varphi=\sum_x\braket\psi{\eta_x}\braket{\eta_x}\varphi
  =\sum_x\frac1{v_x}\,
  \underbrace{\braket0{\eta_x}\braket{\eta_x}\varphi}_{\text{classical}}\;
  \underbrace{\braket\psi{\eta_x}\braket{\eta_x}0}_{\text{quantum}}.
  \label{eq:res2}
\end{equation}
The second factor is the interference term measured on the quantum computer, Eq.~\eqref{eq:measured}.
The first involves only the vacuum and the target, and is computed on a classical computer.
Combining the two, each recorded pair $(\theta,x)$ gives the single-shot estimate
\begin{equation}
  \hat c_\varphi=\frac2{v_x}\,e^{i\theta}\braket0{\eta_x}\braket{\eta_x}\varphi ,
  \label{eq:estimator}
\end{equation}
whose average over the shots is $c_\varphi$ directly by Eqs.~\eqref{eq:measured} and~\eqref{eq:res2}.
Nothing in the experiment refers to the target, so one record of shots serves all targets, including those chosen after the run.

The interference term on outcome $x$ is proportional to the vacuum amplitude $\braket{\eta_x}0$, so the choice of measurement matters.
An outcome never reached by the vacuum records no interference, however often the trial produces it, and an outcome rarely reached by the vacuum records a faint interference term, which the factor $1/v_x$ in Eq.~\eqref{eq:estimator} must amplify together with its noise.
On average over trial and target states, the best an orthonormal-basis measurement can do is to give each outcome the same probability for the vacuum as for the average $\zeta$-particle state (Theorem~\ref{thm:optimal}).
In the $X$ basis both probabilities are uniform, so this holds automatically.
For a single mode, the vacuum is the north pole of the Bloch sphere and the occupied state the south pole, and any readout axis on the equator splits the vacuum evenly between its two outcomes (Fig.~\ref{fig:concept}a).
For $n$ qubits these probabilities multiply, and
\begin{equation}
  v_x=|\braket{\eta_x}0|^2=2^{-n}\qquad\text{for all }x\in\{0,1\}^n .
  \label{eq:flat}
\end{equation}

We call this property \emph{vacuum-flatness}.
Equivalently, the vacuum is maximally coherent with respect to the $X$ basis~\cite{Baumgratz2014,Streltsov2017}: measured on its own, it gives uniformly random outcomes.
Figure~\ref{fig:concept}c contrasts this with the occupation-number ($Z$) readout of a fermionic register, where the vacuum falls on a single outcome that the trial cannot produce, the two branches never meet, and the phase is lost. On the equator, all outcomes receive an equal share of the vacuum and record an interference term proportional to one amplitude of the trial.
Two pieces of intuition from quantum optics support this picture.
The vacuum plays a role analogous to the local oscillator of homodyne detection~\cite{Lvovsky2009}, with $\theta$ its phase and each outcome a detector that receives the local-oscillator intensity $v_x$; the $X$ readout illuminates all detectors equally.
And the measurement is chosen by where the information sits, here in the interference between vacuum and trial, much as sorting light into suitable spatial modes recovers information that direct imaging loses~\cite{Tsang2016,Lvovsky2026}.
With Eq.~\eqref{eq:flat}, the single-shot estimate becomes
\begin{equation}
  \hat c_\varphi=2^{\frac{n}{2}+1}\,e^{i\theta}\braket{\eta_x}\varphi .
  \label{eq:estimator-x}
\end{equation}

The superposition~\eqref{eq:probe} is prepared directly from a particle-conserving trial circuit $\ket\psi=U\ket{\mathrm{HF}}$, where $\ket{\mathrm{HF}}$ is a reference determinant such as Hartree-Fock with occupied modes $j_1<\dots<j_\zeta$.
Circuits built from Givens rotations and number--number interactions, such as tUPS~\cite{Burton2023} and unitary coupled cluster~\cite{peruzzo2014variational}, satisfy $U\vac=\vac$ (any known global phase $U\vac=e^{-i\alpha}\vac$ is absorbed into $\theta$).
Starting from $\ket{0\cdots0}$, a Hadamard gate $H$ and a phase gate $P(\theta)$ on qubit $j_1$, followed by CNOT gates from $j_1$ to $j_2,\dots,j_\zeta$, prepare $\frac1{\sqrt2}(\vac+e^{i\theta}\ket{\mathrm{HF}})$; applying $U$ fixes the vacuum branch and maps $\ket{\mathrm{HF}}$ to $\ket\psi$, producing $\ket{\chi_\theta}$ before the $X$-basis Hadamard readout.

Classically, the amplitude $\braket{\eta_x}\varphi$ of a Slater determinant $\ket\varphi=\prod_{l=1}^{\zeta}\bigl(\sum_jV_{jl}a_j^\dagger\bigr)\vac$ is, up to the factor $2^{-n/2}$, the sum of all $\zeta\times\zeta$ minors of the $n\times\zeta$ matrix $\Phi_x=\Xi_xV$, where $\Xi_x=\mathrm{diag}\bigl((-1)^{x_1},\dots,(-1)^{x_n}\bigr)$.
A classical minor-summation identity~\cite{Ishikawa1995} turns this sum into a single Pfaffian,
\begin{equation}
  \hat c_\varphi=2\,e^{i\theta}\,\Pf\bigl(\Phi_x^{T}J\,\Phi_x\bigr),\qquad J_{ij}=\operatorname{sgn}(j-i),
  \label{eq:pfaffian}
\end{equation}
for even $\zeta$, and into a $(\zeta+1)\times(\zeta+1)$ bordered Pfaffian for odd $\zeta$ (Appendix~A).
Finally, in chemistry the trial $\ket\psi$ is usually real in the occupation basis, so its interference amplitude $\braket0{\eta_x}\braket{\eta_x}\psi$ is real. Two opposite phases, $\theta\in\{0,\pi\}$ with equal probabilities, then suffice, and $\hat c^{\,\mathbb R}_\varphi=\frac12\hat c_\varphi$ is an unbiased estimate of $c_\varphi$ for all targets.

\FloatBarrier
\subsection*{Performance and scaling}
Equinox improves on shadow-based overlap protocols across four resources: measurement circuit depth, ancilla overhead, shot budget and classical post-processing.

On the quantum processor, all Equinox shots use the same measurement setting: a single parallel layer of Hadamard gates, requiring zero entangling gates after the trial circuit.
At most four different circuits in total (or two for real states), compiled once before the experiment, are required.
By contrast, Clifford~\cite{Huang2020,Huggins2022}, matchgate~\cite{Zhao2021,Wan2023} and orbital-rotation~\cite{Low2022,Zhao2026,NappiArienzo2026} shadows must sample, compile and load many different random measurement circuits.
These typically append $O(n^2)$ two-qubit gates, or $O(n\log n)$ in the most efficient known matchgate constructions with all-to-all connectivity~\cite{west2026strong}, which can rival or exceed the number in the trial circuit itself (already $+256$ CZ gates on average for the $20$-qubit H$_{10}$ experiment below).

State preparation is ancilla-free for both even and odd particle numbers.
Preparing $\frac1{\sqrt2}(\vac+e^{i\theta}\ket{\mathrm{HF}})$ acts solely on the $n$ system qubits, adding $\zeta-1$ CNOT gates arrangeable in depth $\lceil\log_2\zeta\rceil$ with all-to-all connectivity and a single-qubit phase gate $P(\theta)$.
Competing phase-sensitive protocols typically require extra qubits or controlled operations: Hadamard tests~\cite{Cleve1998} require an ancilla and controlled execution of the entire trial circuit $U$; orbital-rotation shadows use up to $\zeta$ ancilla qubits~\cite{Low2022,Zhao2026}, or none when the reference has the same particle number as the trial~\cite{NappiArienzo2026}; and matchgate shadows~\cite{Wan2023} require an ancilla mode for odd-$\zeta$ trials. Because single-qubit equatorial readouts couple even- and odd-parity sectors locally, Equinox needs no ancilla at odd $\zeta$, with classical decoding simply switching to the bordered Pfaffian of Appendix~A at the same asymptotic cost.

The number of shots needed to reach a target statistical precision is governed by the single-shot second moment, which follows from Eq.~\eqref{eq:fringe} in closed form (Appendix~B): for unit vectors $\ket\psi$ and $\ket\varphi$,
\begin{equation}
  \E\,|\hat c_\varphi|^2=2+2\,\Omega_{\psi\varphi},\qquad
  \Omega_{\psi\varphi}=\sum_x\frac{p_x(\psi)\,p_x(\varphi)}{v_x},
  \label{eq:moment}
\end{equation}
where $p_x(\chi)=|\braket{\eta_x}\chi|^2$.
Any occupation-number state gives each outcome probability $2^{-n}$, so $\Omega_{\psi\varphi}=1$ and $\E|\hat c_\varphi|^2=4$ exactly for all occupation-number targets, regardless of the trial state and the number of modes $n$; the same value holds on average over Slater determinants with random orbitals.
For real states, the two-phase estimator has one quarter of this second moment, $\frac12+\frac12\Omega_{\psi\varphi}=1$ (variance $1-c_S^2$ for occupation-number targets $\ket{S}$).
These averages are provably minimal among all orthonormal basis measurements $\{\ket{b}\}$ read against the vacuum with $v_b=|\braket{b}0|^2>0$: writing $P_\zeta$ for the projector onto the $\zeta$-particle sector of dimension $D_\zeta$ and $q_b=\bra{b}P_\zeta\ket{b}/D_\zeta$ for the sector-averaged outcome probability, a single Cauchy--Schwarz step (Appendix~B) yields the following bound.

\begin{figure}[t]
\centering
\includegraphics{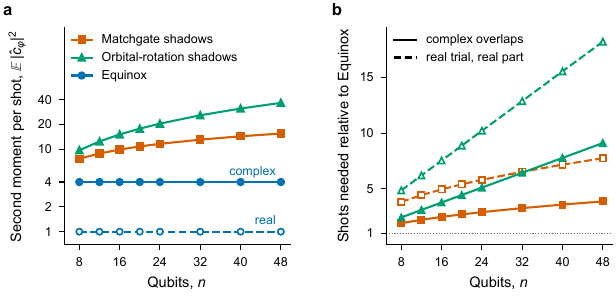}
\caption{\textbf{The average statistical cost of Equinox does not grow with system size.}
\textbf{a}~Single-shot second moment $\E|\hat c_\varphi|^2$, averaged over Slater-determinant targets with random orbitals, at half filling ($\zeta=n/2$).
Solid: complex overlaps.
Dashed, open symbols: real part, for a real trial.
Equinox gives $4$ and $1$ at all $n$, attaining Theorem~\ref{thm:optimal}.
\textbf{b}~Number of shots needed for the same statistical error, relative to Equinox.
}
\label{fig:stats}
\end{figure}

\begin{theorem}
\label{thm:optimal}
If the trial and the target are drawn independently from ensembles whose average is the maximally mixed state of the $\zeta$-particle sector, such as uniformly random states or Slater determinants with uniformly random orbitals, then
\begin{equation}
  \E\,|\hat c_\varphi|^2\;\ge\;4,
  \label{eq:bound}
\end{equation}
or $\ge1$ for the real estimator of real states, with equality in either case if and only if $v_b=q_b$ for all outcomes $b$. The $X$ readout attains both bounds via $v_x=q_x=2^{-n}$, with no knowledge of the trial.
\end{theorem}

Figure~\ref{fig:stats} compares these constant values with the exact averages for vacuum-referenced shadow protocols, which grow with system size at half filling: approximately as $1.91\sqrt n+2.25$ for matchgate shadows~\cite{Wan2023} ($15.5$ at $48$ qubits) and linearly with $n$ for orbital-rotation shadows~\cite{Zhao2026}.
Across $8$ to $48$ qubits, shadow methods need $2$ to $18$ times as many shots as Equinox for equal statistical error: $2.5$ to $3.9$ times for complex overlaps and $4.9$ to $7.7$ times for real overlaps with matchgate shadows at $16$ to $48$ qubits.
A recent ancilla-free variant of orbital-rotation shadows, whose reference has the same particle number as the trial, also has a reported variance that increases linearly with the number of particles~\cite{NappiArienzo2026}.

\begin{figure}[!htb]
\centering
\includegraphics{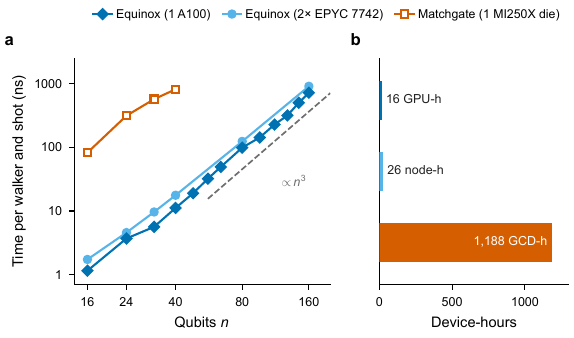}
\caption{\textbf{Classical decoding cost.}
\textbf{a}~Time per target (walker) and shot at half filling.
Equinox: measured on one node of two AMD EPYC 7742 CPUs ($128$ cores) and on one NVIDIA A100 GPU.
Matchgate shadows: one die of an AMD MI250X GPU, derived from the cost of computing walker overlaps reported in ref.~\cite{Jiang2026} (Table~S3.1, labelling).
Dashed: $n^3$. \textbf{b}~Device-hours for the overlaps of $81{,}920$ walkers with $6.4\times10^7$ shots at $40$ qubits.
Matchgate shadows: overlap evaluation only, as reported in ref.~\cite{Jiang2026}, in hours of one MI250X die (GCD-h).
Equinox: extrapolated from a measured run with $10^5$ shots.
}
\label{fig:decoding}
\end{figure}

Classical post-processing is equally lightweight, requiring $O(n\zeta^2+\zeta^3)$ operations per shot and target (Appendix~A).
Each shot enters Eq.~\eqref{eq:pfaffian} only through $n$ signs multiplying the rows of the target orbital matrix $V$, which is shared by all shots.
The matrix products can therefore be evaluated in batches of shots. Each pair of shot and target then requires a single Pfaffian, of size $\zeta\times\zeta$ for even $\zeta$ and $(\zeta+1)\times(\zeta+1)$ for odd $\zeta$, with no shadow channel inversion, polynomial interpolation or truncation threshold. 
In contrast, matchgate decoders must undo mode-dependent damping, by interpolation over $O(n)$ Pfaffians per shot and target~\cite{Wan2023,ZhaoQPU2026,Jiang2026} or with $O(n^3)$ algorithms~\cite{Nappi2026,Jiang2026}.
From $16$ to $40$ qubits at half filling, Equinox takes $1.2$ to $11$\,ns per walker and shot on one NVIDIA A100 GPU ($1.7$ to $18$\,ns on one dual-socket AMD EPYC 7742 node), $71$ to $101$ times faster than matchgate shadow decoding on one die of an AMD MI250X GPU, according to the timings reported in a recent QC-AFQMC study of up to $40$ qubits~\cite{Jiang2026} (Fig.~\ref{fig:decoding}a).
The matchgate times are not our measurements, as they are the GPU hours reported there divided by the numbers of walkers and shots, on a different GPU, so the ratio is indicative; orbital-rotation shadows~\cite{Zhao2026,NappiArienzo2026} are not included.
At $40$ qubits, ref.~\cite{Jiang2026} decodes each spin sector separately, whereas we timed general determinants over all modes. 
Equinox estimates factorise by spin in the same way, so our times could be reduced further this way.
By extrapolation, evaluating the $5.3\times10^{12}$ single-shot overlaps used as training data for the $40$-qubit hydrogen chain in that study would drop from $1{,}188$ MI250X die-hours to $16$ A100 GPU-hours or $26$ CPU node-hours, a $73$-fold reduction (Fig.~\ref{fig:decoding}b).
Because evaluation uses direct pivoted elimination without polynomial interpolation, no shot is discarded and double-precision evaluation stays accurate to machine precision at scale, with a median relative error of $1.3\times10^{-15}$ at $16$ qubits and $2.8\times10^{-14}$ at $160$ qubits.

\subsection*{Hardware experiments and applications}
We first ran Equinox and matchgate shadows~\cite{Wan2023} side by side on the IBM quantum processor \texttt{ibm\_phoenix}, with raw counts and no twirling, dynamical decoupling or readout-error mitigation.
The system is a linear H$_{10}$ chain at a bond spacing of $2.0$\,\AA{} in the cc-pVDZ basis, with a $(10\mathrm{e},\,10\mathrm{o})$ active space of Pipek--Mezey-localised orbitals ($n=20$ qubits), compiled onto $20$ connected qubits with median CZ and readout errors of $0.14\%$ and $0.39\%$.
The trial is a two-layer paired tUPS state~\cite{Burton2023}, which is real and has a noiseless energy $18.2$\,mHa above the exact active-space energy of $-4.9997$\,Ha.
Including the preparation of $\frac1{\sqrt2}(\vac+e^{i\theta}\ket{\mathrm{HF}})$, it compiles to $315$ two-qubit (CZ) gates with a two-qubit depth of $63$.
The Equinox circuits add only a virtual-$Z$ phase $\theta\in\{0,\pi\}$ and Hadamard gates, whereas the random matchgate readouts add $256$ CZ gates on average, for a mean two-qubit depth of $160$.

Each method used $10^4$ shots, with the same compiled trial state: two Equinox circuits ($\theta\in\{0,\pi\}$) of $5{,}000$ shots each, and $2{,}000$ random matchgate circuits of $5$ shots each.
Equinox used $4$\,s of quantum processing unit (QPU) time in a single job, against $80$\,s for the matchgate circuits, submitted as $20$ jobs: a $20$-fold difference for the same number of shots.

We compare the six largest overlaps of the trial state, which belong to the Hartree-Fock determinant and to five pair excitations between localised orbitals, with standard errors computed across shots for Equinox and across circuits for matchgate shadows.
The Equinox estimates all have the correct sign and lie $3.7$ to $16$ standard errors from zero, although device noise leaves only $13$--$38\%$ of their noiseless magnitudes.
None of the matchgate estimates can be distinguished from zero: they lie $0.5$ to $1.1$ standard errors from it, counting the errors of both the real and imaginary parts.
For the Hartree-Fock determinant (noiseless overlap $0.588$), Equinox gives $0.160\pm0.010$, and matchgate shadows give $(0.005\pm0.012)+(0.019\pm0.014)i$ before the phase rotation described below, and  $(0.020\pm0.014)+(0.0\pm0.012)i$ after it.
Comparing real parts after this rotation, the standard errors of matchgate shadows are $1.4$ times larger (median), so for the same statistical error they need about twice as many shots.

We then used the measured overlaps as input to two hybrid quantum-classical methods, tailored coupled cluster and QC-AFQMC.
Both use overlaps only through their ratios, so the part of the damping that is common to all overlaps cancels, while its variation between determinants remains as an error.
We rotated all matchgate overlaps by one global phase, chosen to make the Hartree–Fock overlap real and positive (Ref.~\cite{Scheurer2024} uses the largest coefficient instead); this leaves their ratios unchanged. We chose the Hartree-Fock phase because it is the more favourable choice for matchgate shadows: with the phase of the largest coefficient, the tailored coupled-cluster equations below converge for only $35$ of $200$ bootstrap resamples, against $108$.

\begin{figure}[t]
\centering
\includegraphics{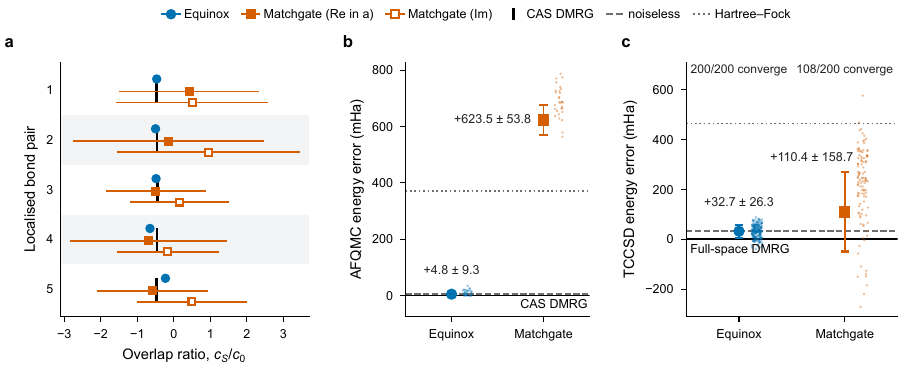}
\caption{\textbf{Overlaps and energies from a superconducting quantum processor.}
Linear H$_{10}$ in cc-pVDZ at $2.0$\,\AA{}, $(10\mathrm{e},\,10\mathrm{o})$ active space, $n=20$ qubits, two-layer paired tUPS trial, on \texttt{ibm\_phoenix}, with $10^4$ shots per method, raw counts and no error mitigation.
\textbf{a}~Overlap ratios $c_S/c_0$ for the pair excitations of the five localised bonds, with active-space (CAS) DMRG values.
\textbf{b}~Active-space AFQMC energy relative to active-space DMRG ($-4.9997$\,Ha).
\textbf{c}~Tailored CCSD energy in the full cc-pVDZ basis relative to full-space DMRG ($-5.0948$\,Ha). Error bars in all panels are one standard deviation over bootstrap resamples (small dots: $30$ resamples in \textbf{b}, the converged ones out of $200$ in \textbf{c}).
}
\label{fig:hardware}
\end{figure}

For the five pair excitations within the localised bonds, the ratios $c_S/c_0$ to the Hartree-Fock overlap $c_0=\braket\psi{\mathrm{HF}}$ are close to $-0.47$ in active-space density-matrix renormalisation group (DMRG)~\cite{Zhai2023}, and the noiseless trial state agrees to within $0.01$ (Fig.~\ref{fig:hardware}a).
All five Equinox ratios have the correct sign, and three of them agree with DMRG within one standard error; the other two, $-0.65\pm0.07$ and $-0.23\pm0.06$, deviate by about $3$ and $4$ standard errors.
The real and imaginary parts of the matchgate ratios have uncertainties of $1.4$ to $2.6$, because their denominator is statistically indistinguishable from zero, and none of them is resolved.
We seeded tailored coupled cluster~\cite{Kinoshita2005,Morchen2020,Scheurer2024} with the $875$ active-space single and double amplitudes extracted from the measured ratios (Eqs.~\eqref{eq:tccsd-overlaps}--\eqref{eq:tccsd-amplitudes} below) and solved classically for the remaining cc-pVDZ amplitudes, allowing up to $150$ iterations.
With the Equinox overlaps the equations converge in $12$ iterations, against $11$ with the noiseless overlaps of the same circuit, and they converge for all $200$ bootstrap resamples; the energy lies $32.7\pm26.3$\,mHa above full-space DMRG ($-5.0948$\,Ha, $50$ orbitals, bond dimension $D=500$), against $34.3$\,mHa with the noiseless overlaps (Fig.~\ref{fig:hardware}c).
Coupled cluster with a real Hamiltonian requires real amplitudes, so for this step we kept only the real parts of the rotated matchgate overlaps.
With these, the equations converge in $33$ iterations for the full data set, to an energy $110\pm159$\,mHa above full-space DMRG and $76$\,mHa above the noiseless one, but only for $108$ of the $200$ resamples; the uncertainty, taken from the converged resamples, is six times that of Equinox.

The measured overlaps of all $63{,}504$ determinants of the $(5\alpha,5\beta)$ sector, with the rotated matchgate overlaps kept complex, define a trial wavefunction for active-space phaseless AFQMC~\cite{Zhang2003} ($100$ walkers, time step $0.01$, $7{,}500$ production steps after $2{,}500$ equilibration steps).
The energy obtained with the noiseless overlaps lies $4.7\pm0.4$\,mHa above active-space DMRG; the Equinox overlaps give $4.8\pm9.3$\,mHa, in agreement with it, and the matchgate overlaps $624\pm54$\,mHa, with uncertainties estimated from $30$ bootstrap resamples (Fig.~\ref{fig:hardware}b).
The matchgate energy lies $253$\,mHa above the Hartree-Fock energy.
At an equal number of shots, Equinox therefore yields usable energies from this circuit, whereas matchgate shadows do not.

To test Equinox in a strongly correlated regime with deeper circuits, we ran a $24$-qubit experiment on \texttt{ibm\_phoenix} for a stretched linear H$_{12}$ chain at a bond spacing of $2.4$\,\AA{} in the cc-pVDZ basis ($60$ spatial orbitals, all electrons correlated).
Occupied and virtual active orbitals were localised separately by the Pipek--Mezey method to form a $(12\mathrm{e},\,12\mathrm{o})$ active space and mapped onto a $2\times 12$ ladder whose two rails carry the $\alpha$ and $\beta$ spin sectors, with median CZ and readout errors of $0.13\%$ and $0.38$--$0.39\%$.
We variationally optimised paired tUPS trial states~\cite{Burton2023} with one layer ($L=1$) and two layers ($L=2$), whose noiseless active-space energies improve from $-5.8710$\,Ha at $L=1$ to $-5.9044$\,Ha at $L=2$, approaching the active-space DMRG energy of $-5.9167$\,Ha (bond dimension $D=250$).
Including the $19$ and $21$ CZ gates that prepare $\frac1{\sqrt2}(\vac+e^{i\theta}\ket{\mathrm{HF}})$, the compiled circuits contain $212$ CZ gates at $L=1$ (two-qubit depth $38$, total depth $147$, duration $6.08\,\mu$s) and $415$ CZ gates at $L=2$ (two-qubit depth $70$, total depth $255$, duration $9.87\,\mu$s), followed only by Hadamard gates on all $24$ qubits for the $X$-basis readout.
Because the trial states are real and all shots share this fixed $X$-basis readout, each trial state requires only two circuits corresponding to $\theta\in\{0,\pi\}$.
Collecting $250{,}000$ shots per phase ($500{,}000$ per trial state), with dynamical decoupling and raw counts without post-selection, twirling or readout-error mitigation, required only $15$ and $17$\,s of QPU time at $L=1$ and $L=2$ (roughly a fifth of the QPU time that was required to obtain 50x fewer matchgate shots in our previous 20-qubit experiment).
This is possible thanks to the lack of randomness in the circuits.
We did not run matchgate shadows for this system: at the QPU time per shot of the $20$-qubit experiment, $500{,}000$ shots would take more than an hour per trial state.

\begin{figure}[t]
\centering
\includegraphics{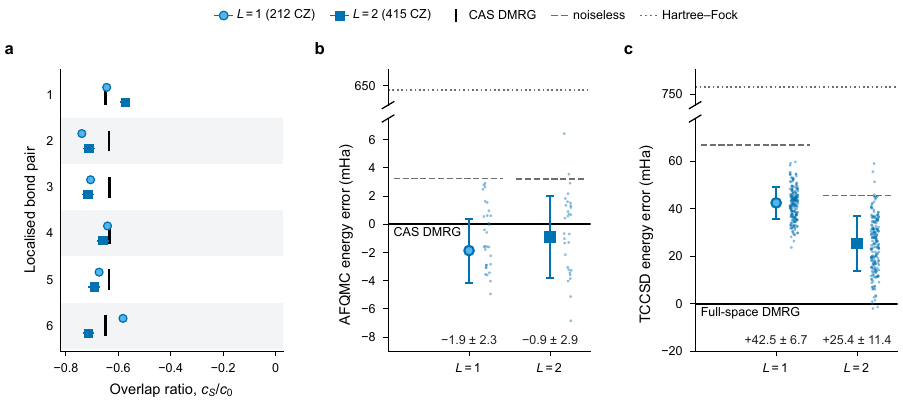}
\caption{\textbf{QC-AFQMC and tailored coupled cluster on $24$ qubits for stretched H$_{12}$ from $X$-basis measurements alone.}
Linear H$_{12}$ in cc-pVDZ at $2.4$\,\AA{}, $(12\mathrm{e},\,12\mathrm{o})$ Pipek--Mezey active space, $n=24$ qubits, with one-layer ($212$ CZ, two-qubit depth $38$) and two-layer ($415$ CZ, two-qubit depth $70$) paired tUPS trials on \texttt{ibm\_phoenix} ($500{,}000$ shots per trial state, raw counts with dynamical decoupling and no error mitigation).
\textbf{a}~Measured overlap ratios $c_S/c_0$ for the pair excitations of the six localised bonds along the chain, alongside active-space (CAS) DMRG values ($D=250$).
\textbf{b}~Active-space AFQMC energy relative to active-space DMRG ($-5.9167$\,Ha).
\textbf{c}~Tailored CCSD energy in the full cc-pVDZ basis relative to full-space $60$-orbital DMRG ($-6.0304$\,Ha, $D=500$). Error bars in all panels are one standard deviation over bootstrap resamples (small dots: the $30$ resamples in \textbf{b}; $200$ resamples in \textbf{c}).}
\label{fig:h12}
\end{figure}

From the $500{,}000$ outcomes of each run we decode all $1{,}819$ Hartree-Fock, single ($72$) and double ($1{,}746$) overlaps in the active space.
At $2.4$\,\AA{} the ground state is strongly multireference, with a Hartree-Fock overlap magnitude of $0.276$ in active-space DMRG ($0.355$ and $0.332$ in the noiseless $L=1$ and $L=2$ states).
Device noise further damps the Hartree-Fock overlap to $33\%$ of its noiseless value at $L=1$ ($0.1176\pm0.0014$) and $20\%$ at
$L=2$ ($0.0651\pm0.0014$), yet Equinox resolves them at $84$ and $46$ standard errors from zero.
The largest excited determinants are the six pair excitations within the localised bonds along the chain, resolved at $49$ to $62$ standard errors at $L=1$ and $27$ to $33$ at $L=2$.
In the overlap ratios $c_S/c_0$, much of this damping is expected to cancel, as above. The measured ratios lie between $-0.57$ and $-0.74$, around the active-space DMRG values near $-0.64$ (Fig.~\ref{fig:h12}a), with a scatter that exceeds their statistical errors.

Tailored CCSD partitions the cluster operator into active-space and external parts, $\hat{T}=\hat{T}_1^{\mathrm{CAS}}+\hat{T}_2^{\mathrm{CAS}}+\hat{T}_1^{\mathrm{ext}}+\hat{T}_2^{\mathrm{ext}}$, where $\hat{T}^{\mathrm{ext}}$ collects all single and double excitations involving at least one orbital outside the active space.
From the active-space overlaps~\cite{Scheurer2024}
\begin{equation}
  c_0 = \braket{\psi}{\mathrm{HF}}, \qquad c_i^a = \braket{\psi}{\Phi_i^a}, \qquad c_{ij}^{ab} = \braket{\psi}{\Phi_{ij}^{ab}},
  \label{eq:tccsd-overlaps}
\end{equation}
where $i,j$ and $a,b$ label occupied and virtual active orbitals, intermediate-normalised conversion gives the active-space singles and doubles~\cite{Morchen2020},
\begin{equation}
  t_i^a = \frac{c_i^a}{c_0}, \qquad t_{ij}^{ab} = \frac{c_{ij}^{ab}}{c_0} - \frac{c_i^a c_j^b - c_i^b c_j^a}{c_0^2},
  \qquad i,j,a,b \in \mathrm{CAS},
  \label{eq:tccsd-amplitudes}
\end{equation}
which enter purely as homogeneous ratios and are held frozen in the full-space CCSD ansatz while solving the standard projection equations classically for $\hat{T}^{\mathrm{ext}}$.

At this stretched geometry, standard restricted CCSD in the full cc-pVDZ basis fails to converge, even with damping and level shifting (Table~\ref{tab:h12_energies}).
Supplying the $1{,}818$ active-space amplitudes from the $1{,}819$ measured overlaps via Eqs.~\eqref{eq:tccsd-overlaps}--\eqref{eq:tccsd-amplitudes} restores tailored CCSD convergence across both circuits and all $200$ bootstrap resamples of the shot records, improving substantially on the Hartree-Fock energy of $-5.2697$\,Ha and active-space DMRG at $-5.9167$\,Ha (Fig.~\ref{fig:h12}c).
Increasing the number of layers from $L=1$ to $L=2$ lowers the noiseless tailored CCSD energy by $21.3$\,mHa, from $-5.9635$ to $-5.9849$\,Ha, and the hardware energies track this improvement despite nearly doubling the CZ gate count and circuit depth: $L=1$ gives $-5.9879\pm0.0067$\,Ha ($718$\,mHa below Hartree-Fock), whereas $L=2$ lowers the energy by a further $17.1$\,mHa to $-6.0050\pm0.0114$\,Ha ($735$\,mHa below
Hartree-Fock).
Both hardware energies lie a similar distance below their noiseless counterparts (by $24.4\pm6.7$\,mHa at $L=1$ and $20.1\pm11.4$\,mHa at $L=2$) reflecting a downward bias from device noise on the non-variational coupled-cluster energy rather than an improvement over the noiseless trial state, with the $L=2$ hardware result remaining as close to its noiseless benchmark as $L=1$. Relative to classical references, the $L=2$ hardware energy matches tailored CCSD seeded with active-space DMRG amplitudes ($-6.0064$\,Ha) and lies $25.4\pm11.4$\,mHa above full-space $60$-orbital DMRG ($-6.0304$\,Ha, $D=500$; compared with $42.5\pm6.7$\,mHa at $L=1$).

We also used the overlaps of all $853{,}776$ determinants of the $(6\alpha,6\beta)$ sector as the trial wavefunction for active-space phaseless AFQMC, with the settings of the $20$-qubit experiment (Fig.~\ref{fig:h12}b).
With the noiseless overlaps the energies are $-5.9135\pm0.0011$\,Ha at $L=1$ and $-5.9136\pm0.0003$\,Ha at $L=2$, both about $3$\,mHa above active-space DMRG, although the energies of the two trial states themselves differ by $33$\,mHa.
The hardware overlaps give $-5.9186\pm0.0023$ and $-5.9176\pm0.0029$\,Ha ($30$ bootstrap resamples), which is $1.9\pm2.3$ and $0.9\pm2.9$\,mHa below active-space DMRG, and $5.1$ and $4.1$\,mHa below the noiseless energies.
As for tailored CCSD, this downward shift is not an improvement over the noiseless trial state, because the phaseless AFQMC energy is not variational.

\begin{table}[!htb]
\centering
\caption{\textbf{Full-space cc-pVDZ energies for stretched linear H$_{12}$ at $2.4$\,\AA{} ($60$ spatial orbitals).}
Energy differences $\Delta E = E - E_{\mathrm{DMRG}}$ are reported relative to full-space $60$-orbital DMRG ($D=500$).
All standard restricted CCSD attempts ran for $1{,}500$ iterations without converging, whereas Equinox tailored CCSD converged for both trial states and all $200$ bootstrap resamples.
}
\label{tab:h12_energies}
\small
\begin{tabular}{@{}lrrl@{}}
\toprule
Method & Energy (Ha) & $\Delta E$ (mHa) & Status / notes \\
\midrule
RHF & $-5.2697$ & $+760.7$ & Converged \\
CAS$(12\mathrm{e},12\mathrm{o})$ DMRG ($D=250$) & $-5.9167$ & $+113.6$ & Active space only \\
TCCSD, CAS DMRG amplitudes & $-6.0064$ & $+24.0$ & Converged \\
Full-space DMRG ($D=500$) & $-6.0304$ & $0.0$ & Reference ($60$ orbitals) \\
\midrule
CCSD (default DIIS, space $8$) & $-6.2511$ & $-220.7$ & Not converged ($1{,}500$ it.) \\
CCSD (DIIS $12$, level shift $0.3$) & $-6.1438$ & $-113.4$ & Not converged ($1{,}500$ it.) \\
CCSD (DIIS $16$, shift $0.5$, damp $0.5$) & $-6.1428$ & $-112.4$ & Not converged ($1{,}500$ it.) \\
CCSD (DIIS $12$, damp $0.5$) & $-6.0841$ & $-53.7$ & Not converged ($1{,}500$ it.) \\
\midrule
Trial circuit, $L=1$ (noiseless) & $-5.8710$ & $+159.3$ & Active space ($212$ CZ) \\
TCCSD, $L=1$ (noiseless) & $-5.9635$ & $+66.8$ & Converged \\
TCCSD, $L=1$ (\texttt{ibm\_phoenix}, $500$k shots) & $-5.9879 \pm 0.0067$ & $+42.5 \pm 6.7$ & Converged ($200/200$) \\
Trial circuit, $L=2$ (noiseless) & $-5.9044$ & $+126.0$ & Active space ($415$ CZ) \\
TCCSD, $L=2$ (noiseless) & $-5.9849$ & $+45.5$ & Converged \\
TCCSD, $L=2$ (\texttt{ibm\_phoenix}, $500$k shots) & $-6.0050 \pm 0.0114$ & $+25.4 \pm 11.4$ & Converged ($200/200$) \\
\bottomrule
\end{tabular}
\end{table}

\FloatBarrier
\section*{Discussion}
Equinox replaces randomised shadow tomography of a fermionic trial state with a fixed equatorial readout against the vacuum, which requires no entangling gates.
Rather than inverting the measurement channel of a random Gaussian or Clifford ensemble, the protocol exploits two properties of the vacuum: particle-conserving circuits leave $\vac$ untouched, and equatorial $X$-basis measurements spread it uniformly across all $2^n$ bit strings.
In the same basis, the amplitude of a Slater determinant on each bit string is a single Pfaffian.
Together, these properties remove random readout compilation and entangling measurement gates, avoid ancillas at both even and odd particle numbers, saturate the vacuum-referenced variance bound at all system sizes, and keep classical post-processing fast and accurate to machine precision well beyond $100$ qubits.

Because methods such as QC-AFQMC and TCCSD use overlaps only through ratios, the part of the noise-induced damping that is common to all overlaps cancels, which may explain why raw, unmitigated hardware counts suffice even at $415$ two-qubit gates on $24$ qubits where the reference overlap is damped fivefold; its variation between determinants remains as an error in the energies.
Combined with target-agnostic measurement records that can be queried for arbitrary determinants after the quantum run, this makes Equinox directly applicable to large-active-space tailored and externally corrected coupled cluster, full-scale QC-AFQMC walks with tens of thousands of walkers, and state certification for fault-tolerant quantum phase estimation.

These results establish Equinox as a practical primitive for fermionic overlap estimation at scale, in which a single fixed measurement against the vacuum gives access to all target overlaps.
The protocol is within reach of present quantum processors and carries over directly to fault-tolerant devices.


\subsection*{Competing interests}
Elements of this work are the subject of one or more pending patent applications filed by companies of the Algorithmiq group.

\subsection*{Use of AI tools}
The authors used Claude Opus 5.5 (Anthropic) for research and manuscript preparation.
The authors take full responsibility for the content of this article.

{\small
\bibliographystyle{naturemag}

}

\setcounter{equation}{0}
\renewcommand{\theequation}{A\arabic{equation}}
\section*{Appendix}

\subsection*{A\quad Pfaffian evaluation of single-shot estimates}
The modes $j=1,\dots,n$ have creation operators $a_j^\dagger$, and the Jordan--Wigner transformation maps $a_j^\dagger=Z_1\cdots Z_{j-1}\,\sigma_j^+$ with $\sigma^+=\ket1\bra0$.
For a set of modes $S=\{s_1<\dots<s_\zeta\}$, $\ket S=a_{s_1}^\dagger\cdots a_{s_\zeta}^\dagger\vac$ is the computational-basis state with ones on $S$, with no sign, because each $a_{s_k}^\dagger$ acts after the modes above $s_k$ have been filled and before those below. A Slater determinant with orbital matrix $V\in\mathbb C^{n\times\zeta}$, $V^\dagger V=\mathbb I$, has amplitudes $\braket S\varphi=\det V_S$, where $V_S$ collects the rows of $V$ in $S$.
The $X$-basis states $\xt$ satisfy $\braket{\eta_x}S=2^{-n/2}(-1)^{\sum_{j\in S}x_j}$, and in particular $\braket{\eta_x}0=2^{-n/2}$.

Expanding $\ket\varphi$ in occupation-number states therefore gives $2^{n/2}\braket{\eta_x}\varphi=\sum_{|S|=\zeta}(-1)^{\sum_{j\in S}x_j}\det V_S=\sum_{|S|=\zeta}\det(\Phi_x)_S$, the sum of all maximal minors of $\Phi_x=\Xi_xV$. For an $n\times\zeta$ matrix $A$ and $J_{ij}=\operatorname{sgn}(j-i)$, the minor-summation formula~\cite{Ishikawa1995} gives
\begin{equation}
  \sum_{|S|=\zeta}\det A_S=\Pf\bigl(A^TJA\bigr)\quad(\zeta\text{ even}),\qquad
  \sum_{|S|=\zeta}\det A_S=\Pf\begin{pmatrix}0&\mathbf 1^TA\\-A^T\mathbf 1&A^TJA\end{pmatrix}\quad(\zeta\text{ odd}),
  \label{eq:minorsum}
\end{equation}
with $\mathbf 1$ the all-ones vector.
Forming $\Phi_x$ costs $O(n\zeta)$, forming $\Phi_x^TJ\Phi_x$ costs $O(n\zeta^2)$, since $J\Phi_x$ is a prefix sum, and a pivoted Pfaffian costs $O(\zeta^3)$~\cite{Wimmer2012}.

\subsection*{B\quad Second moment and proof of Theorem~\ref{thm:optimal}}
Let $\{\ket{b}\}$ be an orthonormal basis with $v_b=|\braket{b}0|^2$, and $\hat c_\varphi=\frac2{v_b}e^{i\theta}\braket0{b}\braket{b}\varphi$ (which is unbiased whenever $v_b>0$ on all outcomes with $\braket{b}\psi\ne0$), so that $|\hat c_\varphi|^2=4p_b(\varphi)/v_b$ with $p_b(\chi)=|\braket{b}\chi|^2$.
Averaging Eq.~\eqref{eq:fringe} over the phases with $\sum_\theta p(\theta) e^{i\theta}=0$ leaves $\sum_\theta P(b|\theta)p(\theta)=\frac12(v_b+p_b(\psi))$, hence
\begin{equation}
  \E\,|\hat c_\varphi|^2=\sum_b\tfrac12\bigl(v_b+p_b(\psi)\bigr)\frac{4p_b(\varphi)}{v_b}
  =2\sum_bp_b(\varphi)+2\sum_b\frac{p_b(\psi)\,p_b(\varphi)}{v_b}=2+2\,\Omega_{\psi\varphi},
  \label{eq:moment-proof}
\end{equation}
where the first sum equals $1$ because $v_b>0$ on all outcomes that $\ket\varphi$ can produce.
This is Eq.~\eqref{eq:moment} for the $X$ basis, and for a real trial with $\theta\in\{0,\pi\}$ and $\hat c^{\,\mathbb R}_\varphi=\frac12\hat c_\varphi$ the second moment is a quarter of Eq.~\eqref{eq:moment-proof}, $\frac12+\frac12\Omega_{\psi\varphi}$.
For an occupation-number state, $p_x=2^{-n}=v_x$ for all $x$, so $\Omega_{\psi\varphi}=\sum_xp_x(\psi)=1$.
The average of $\ket\varphi\bra\varphi$ over Slater determinants with Haar-random orbitals is $P_\zeta/D_\zeta$, because the $\zeta$-particle sector is irreducible under orbital rotations, and $\bra{\eta_x}P_\zeta\xt/D_\zeta=2^{-n}$, so the average of $\Omega_{\psi\varphi}$ over such determinants is again $1$, for any trial.

\begin{proof}[Proof of Theorem~\ref{thm:optimal}]
By independence, $\E\,p_b(\psi)p_b(\varphi)=\E\,p_b(\psi)\,\E\,p_b(\varphi)=q_b^2$, so Eq.~\eqref{eq:moment-proof} gives $\E\,|\hat c_\varphi|^2=2+2\sum_bq_b^2/v_b$, the sum running over the outcomes with $q_b>0$, on which $v_b>0$ by assumption.
Since $\sum_bq_b=1$ and $\sum_{b:\,q_b>0}v_b\le1$, the Cauchy--Schwarz inequality gives
\begin{equation}
  1=\Bigl(\sum_b\frac{q_b}{\sqrt{v_b}}\sqrt{v_b}\Bigr)^2\le\sum_b\frac{q_b^2}{v_b}\;\sum_{b:\,q_b>0}v_b\le\sum_b\frac{q_b^2}{v_b},
\end{equation}
which is Eq.~\eqref{eq:bound}.
Equality holds if and only if $q_b/\sqrt{v_b}$ is proportional to $\sqrt{v_b}$ and $\sum_{b:\,q_b>0}v_b=1$, that is, if and only if $v_b=q_b$ for all $b$.
For the $X$ basis, $q_x=\bra{\eta_x}P_\zeta\xt/D_\zeta=2^{-n}=v_x$, since each of the $D_\zeta$ occupation-number states in the sector contributes $|\braket{\eta_x}S|^2=2^{-n}$.
\end{proof}
The same argument bounds the real estimate by $1$ on average, with the same condition for equality.
Appendix~C gives the estimator and its second moment when the reference has a nonzero component along the trial.

\subsection*{C\quad Reference with a component along the trial}
Let $\ket r$ be a known occupation-number state with $a=\braket r\psi\neq0$, and write $\ket\psi=a\ket r+\ket{\psi_\perp}$ with $\braket r{\psi_\perp}=0$.
Applying the phase reflection $R_\theta=\ket r\bra r+e^{i\theta}(\vmathbb 1-\ket r\bra r)$ after $U$, which can be implemented with an $n$-qubit multi-controlled phase gate, prepares $a\ket r+e^{i\theta}\ket{\psi_\perp}$.
With phases satisfying Eq.~\eqref{eq:phases} and outcome weights $v_b=|\braket{b}r|^2$ that do not vanish on the $\zeta$-particle sector, the single-shot estimate
\begin{equation*}
  \hat c^{\,r}_\varphi=\frac1{v_b}\,e^{i\theta}\braket r{b}\braket{b}\varphi
\end{equation*}
has mean $a\braket{\psi_\perp}\varphi$.
For real $\ket\psi$, $\ket r$ and $\{\ket{b}\}$, half of this estimate over $\theta\in\{0,\pi\}$ has the same mean.
Combined with separate occupation-basis shots for $|a|^2$, this gives $a\,c_\varphi=|a|^2\braket r\varphi+a\braket{\psi_\perp}\varphi$, with the phase of $a$ left undetermined.
When $v_b=v$ is constant on the sector, the single-shot second moment is $|a|^2+(1-|a|^2)\,\Omega_{\hat\psi_\perp\varphi}$, with $\ket{\hat\psi_\perp}=\ket{\psi_\perp}/\sqrt{1-|a|^2}$, and a quarter of this in the real two-phase case.

\end{document}